\newcommand{\paperTitle}{\fontsize{16}{19}\selectfont How minimal is the minimal theory of adaptive perception?\\[-0.2em]
  {\normalfont\large Comment on ``On the minimal theory of consciousness implicit in active inference'' by Whyte et al.}}
\newcommand{\shortPaperTitle}{How minimal is the minimal theory of adaptive perception?}

\newcommand{\authorone}{Shervin Safavi}

\newcommand{\afillA}{Computational Neuroscience, Department of Child and Adolescent Psychiatry, Faculty of Medicine, TU Dresden, Dresden, Germany}
\newcommand{\afillB}{Department of Computational Neuroscience, Max Planck Institute for Biological Cybernetics, T\"ubingen, Germany}

\newcommand{\cauthorEmail}{research@shervinsafavi.org}
\newcommand{\cauthorInitials}{SS}

\newcommand{\leadAuthor}{Safavi}

\documentclass[9pt,biorxiv]{lapreprint}

\usepackage[version=4]{mhchem} 
\usepackage{siunitx}    
\usepackage{pdflscape}  
\usepackage{rotating}   
\usepackage{textgreek}  
\usepackage{gensymb}    
\usepackage[misc]{ifsym} 
\usepackage{orcidlink}  
\usepackage{listings}   
\usepackage{colortbl}   
\usepackage{tabularx}   
\usepackage{longtable}  
\usepackage{subcaption}
\usepackage{multirow}
\usepackage{snotez}     
\usepackage{csquotes}   

\DeclareSIUnit\Molar{M}

\title{\paperTitle}

\author[ \orcidlink{0000-0002-2868-530X} 1,2 \Letter]{\authorone}

\affil[1]{\afillA}
\affil[2]{\afillB}

\correspondence{\cauthorEmail}{\cauthorInitials}

\leadauthor{\leadAuthor}
\shorttitle{\shortPaperTitle}

\usepackage{hyperref}
\usepackage{cleveref}

\usepackage{newfloat}

\newcounter{stable}
\newcounter{tempTableCounter}

\crefname{table}{Table}{Tables}
\Crefname{table}{Table}{Tables}
\crefname{stable}{Supp. Table}{Supp. Tables}
\Crefname{stable}{Supp. Table}{Supp. Tables}
\crefname{slongtable}{Supp. Table}{Supp. Tables}
\Crefname{slongtable}{Supp. Table}{Supp. Tables}
\crefname{longtable}{Table}{Tables}
\Crefname{longtable}{Table}{Tables}

\DeclareFloatingEnvironment[fileext=los,name=Supplementary Figure]{sfigure}

\newcommand{\stab}[1]{%
  \hyperref[#1]{Supp. Table~\ref*{#1}}%
}

\AtBeginDocument{%
}

\crefname{equation}{Eq.}{Eq.}
\crefname{figure}{Fig.}{Fig.}
\Crefname{equation}{Eq.}{Eqs.}
\Crefname{figure}{Fig.}{Figs.}

\providecommand{\Crefname}[3]{}%
\crefname{sfigure}{Supp. Fig.}{Supp. Figs.}
\Crefname{sfigure}{Supp. Fig.}{Supp. Figs.}
\crefname{figure}{Figure}{Figure}
\usepackage{xfrac}

\usepackage{xspace}

\usepackage[textsize = tiny,backgroundcolor=blue!8!white]{todonotes}
\newcommand{\cut}[1]{}

\newcommand{\shsc}[1]{}
\newcommand{\shsd}[1]{}
\newcommand{\shstd}[1]{}

\newcommand{\oltextd}[1]{} 

\usepackage[			
	backend=biber,      
        style=numeric-comp, 
	natbib=true,		
	hyperref=true,	    
	alldates=year,      
        mincitenames=1,
        maxcitenames=1,
        sorting=none,
        backref=false
        ]{biblatex}

\renewbibmacro{in:}{}

\DeclareSourcemap{
  \maps[datatype=bibtex]{
    \map{
      \step[fieldset=urldate, null]
    }
  }
}

\DeclareNameAlias{default}{family}
\DeclareNameAlias{sortname}{default}
\DeclareNameAlias{labelname}{default}
\DeclareNameAlias{sortname}{family-given}

\DeclareNameFormat{family}{%
  \usebibmacro{name:family}
  {\namepartfamily}
  {\namepartgiven}
  {\namepartprefix}
  {\namepartsuffix}%
  \usebibmacro{name:andothers}}

\AtBeginDocument{%
  \setlength{\parskip}{0.6em}
  \setlength{\parindent}{0pt}
}

\usepackage{float}
\begin{document}
\maketitle


\begin{abstract}
\citet{whyte2026minimal} offer a constructive and, in our view, rather appealing proposal on the adaptive nature of perception.
Instead of building a theory around a favored experimental paradigm, they
start from a normative framework that casts perception and
action as approximate Bayesian inference in a generative model (active inference), and ask what
account of conscious processing is already implicit in the models that have
been built within it.
The resulting synthesis has several features that we find attractive.
Phenomena that are ordinarily studied by separate communities (the contents
of perception, global brain states, and interoceptive and self-related
processing) are treated within a single formalism, so that the same
quantities can be compared across them.
All of the models optimize the same two objective functions, and these
decompose into a small set of interpretable terms (accuracy, complexity, risk,
ambiguity, and novelty), which makes it possible to ask which term accounts
for which effect.
Importantly, the framework is accompanied by a process theory that maps certain normative accounts onto neuronal dynamics,
so that the models yield quantitative predictions about measurable signals.
Most notably, the account is anchored in the adaptive nature of the
computations that brains perform, rather than
in a taxonomy of phenomenological distinctions.
Precisely because it stems from first principles, however, it also opens a number of novel questions worth asking.
Here, we focus on one of them: the role played by the structure of the agent's internal model, and suggest that perceptual multistability, studied across species, offers a particularly suitable test bed for addressing it.
\end{abstract}

\section*{The centrality of the generative model}

A key pillar of the framework of \citet{whyte2026minimal} is that animals and humans (generically, agents)
build an internal, generative model of their (sensory) world, and that
perception and action amount to inverting and optimizing this model.
\citet{whyte2026minimal} are admirably explicit that the variational principle alone does not deliver the full computational basis; as they put it, \textit{``a complete theory of consciousness needs
more than the principles of optimising an internal model through action and
perception. It must specify the properties of the model itself to be
scientifically useful''.}
We agree, and would like to take the point somewhat further.
Across the models they review, essentially all of the explanatory
work is carried by choices about the \emph{structure} of the generative model
-- which hidden state factors exist, what is conditionally dependent on what,
how deep the hierarchy runs, and how precise each mapping is taken to be.
These structural choices are, at present, largely underdetermined by the framework.
This leaves open which structures are required, how complex they need to be, and,
most consequentially for an account grounded in adaptation, whether that complexity varies across agents.

We suggest that perceptual multistability (the dynamical alternation of perception that
arises when a single sensory input admits more than one interpretation) is a particularly apt domain in which to examine this question.
It has long served as a window onto conscious and unconscious visual processing
\citep[see, e.g.,][]{leopold1999multistablea, brascamp2018multistable, seth2022theories, blake2002visuala, kapoor2022decoding, dwarakanath2023bistability, safavi2014frontala, zou2016binocular, he2023pluralistic, wang2022theory, safavi2022multistability, hesse2026rapid, hesse2020new},
it is discussed at some length by \citet{whyte2026minimal} and, as we argue below, it is a
case in which the structure of the agent's model is unusually legible in behavior.

\section*{Perceptual multistability and the dynamics of the environment}

Perceptual multistability has a notable advantage as a scientific tool: the external input remains constant
while perception fluctuates, so that the switches isolate internal processes
from external ones.
In the account that \citet{whyte2026minimal} review, these switches
are computationally active \cite{safavi2022multistability}:
a perceptual switch is an attentional policy switch.
Two structural commitments generate it.
First, the agent's beliefs about state transitions
\citep[the $\mathbf{B}$ matrix in the formulation of][]{whyte2026minimal}
are never fully precise, on the grounds that the world is ``capricious''.
Second, the precision of the likelihood mapping
is made conditionally dependent on the attentional state.
Attention sharpens the posterior over the dominant percept while the posterior
over the suppressed one decays toward a uniform distribution; its predictive entropy grows; and the ambiguity term of expected free energy eventually makes a switch epistemically attractive.
In terms we have used elsewhere \cite{safavi2022multistability}, there is a ``push'' from the currently
dominant percept, whose information has been exhausted, and a ``pull'' from the suppressed one, about which ignorance accumulates.
Switches are thus internal actions that occasion dominance and suppression, rather than passive
oscillations -- a reframing that we find congenial, having argued for it on
independent grounds \cite{safavi2022multistability, safavi2024decisiontheoretic}.

It is worth noting, however, where the dynamics of the environment live in this account: entirely within $\mathbf{B}$.
In binocular rivalry the physical stimulus does not change at all; the alternation is generated by the agent's model of environmental volatility rather than by volatility in the environment.
The precision of $\mathbf{B}$ thereby sets the characteristic
dominance durations, and in the models at hand it is set by the modeler
rather than being derived from, or learned from, the statistics of any
particular niche. This is not a criticism of the models, which are
deliberately minimal. Rather, it indicates where the framework's own logic
points. If switching dynamics are governed by an agent's internal model of how
quickly the world changes, then agents whose models differ -- because their
ecologies, or their capacities for building such models, differ -- should
switch differently. Hence, depending on the complexity of the models that
animals build of their environment's dynamics, the characteristics of
perceptual switching should change.

There is reason to take this expectation seriously on both sides. On the one
hand, there is substantial evidence that the pace of a species' ecology drives
the tempo of its visual perception across the animal kingdom
\cite{haarlem2026pace, cisek2019resynthesizing, singhal2026timescapes}. On the other, perceptual multistability is itself
strikingly conserved, having been reported in a wide variety of species, from
\emph{Drosophila} through mice and monkeys to humans
\citep[e.g.,][]{carter2020perceptualb,sun2017neural,fernandes2021neural,bogatova2023tugofpeace,drew2026binocular,gelbard-sagiv2018humana},
suggesting an evolutionarily preserved, adaptive computational principle
\citep{knudsen2018neural}. A cross-species approach to perceptual
multistability could therefore be a suitable test bed for investigating
whether, and how, frameworks based on active inference can explain one of the
most venerable phenomena affiliated with consciousness.

\section*{Simple and sophisticated agents}

Taking this approach, perceptual switches may stem from a rich internal model
of environmental dynamics -- which, as we have seen, is also a crucial
component of active inference models -- but they need not. Active inference
internalizes everything, which is faithful to its first principles but leaves
comparatively little room for the environment, and for the agent's response to
it, as explanatory variables in their own right. An agent facing a volatile
world need not build a rich generative model of that volatility; it may
instead rely on a rather simple heuristic that performs nearly as well at a
fraction of the cost. Some animals plausibly do the former and others the
latter, and the same animal may do either depending on the demands of the
task. The framework as presented, however, has no natural place for the agent
that largely does \emph{not} model.
This becomes more relevant once one takes into account the
ubiquity of perceptual multistability across sensory modalities and across a
diverse range of cognitive functions and dysfunctions, including psychiatric
conditions in which the dynamics of switching are systematically altered
\cite{safavi2025perceptual}.
A phenomenon of such reach calls for a fundamental computational treatment in
which both the agent and its environment are allowed to vary.

\section*{A reinforcement learning perspective}

An alternative approach to perceptual multistability that also stems from the adaptive nature of human and animal behavior is reinforcement learning \citep[RL;][]{sutton2018reinforcement, dayan2008decision, neftci2019reinforcement}.
It explains perceptual switches on grounds
similar to those discussed by \citet{whyte2026minimal}, as internal decisions responding
to value and to value-related information
\citep{safavi2022multistability,safavi2024decisiontheoretic}, but offers a
fuller body of computational treatments that bear on the caveat
above. The active inference models discussed by \citet{whyte2026minimal} are model-based
by design, whereas RL encompasses a broader class of approaches, from
model-free control through to fully model-based planning \citep{dayan2008decision}. This breadth matters
because different species have distinct sensory-motor constraints, cognitive
capacities, and environments, which limit the strategies available to them for
adaptive behavior; indeed, recent cross-species work suggests that the degree
of reliance on an internal model is itself one of the dimensions along which
species differ \cite{menichini2025different}. With RL models one can
incorporate a hierarchy of complexities both at the level of the agent (from
simple heuristics, through Markov decision
processes and their partially observable extensions, to active inference as
one member of the family) and, independently, at the level of the
environment. Model comparison across this two-dimensional space is what a
systematic cross-species study of a phenomenon such as perceptual
multistability requires.

\section*{Perceptual switching as internal foraging}

An interesting perspective that emerges from the RL approach is to conceive of
perceptual switches as a form of foraging \citep{safavi2022multistability}. In
foraging, an animal must repeatedly decide whether to continue exploiting a
depleting resource, such as a food patch, or to leave in search of
alternatives \cite{mobbs2018foraging, grima2025foraging}. In multistability,
each percept can be treated as a ``perceptual patch'' with a dynamic value
determined by properties of the sensory input
\cite{brielmann2022computational}; the value of the currently dominant percept
gradually decays, while the expected value of the suppressed one rises, and a
switch occurs when the latter exceeds the former
\cite{safavi2024decisiontheoretic}. Leaving a perceptual patch and leaving a
food patch then become, conceptually, the same decision problem. This
correspondence is supported by neural data: responses in the anterior
cingulate cortex preceding perceptual switches closely resemble those observed
in the same structure during patch-leaving decisions in foraging tasks
\cite{gelbard-sagiv2018humana, hayden2011neuronal}.

The reinforcement learning perspective resonates with the active inference account,
which also casts rivalry in terms of the exploration--exploitation dilemma \citep{whyte2026minimal},
but it further connects to the wide range of policies that have been developed to
explain foraging across species, from the marginal value theorem to fully
model-based decisions \cite{zeraati2025optimal}. That range is precisely the
hierarchy of model complexity whose absence we noted above, and which rung an
agent occupies is consequential.
For instance, when patches replenish slowly, fixed-threshold policies such as the marginal value theorem cease to be optimal, and a complete model of environmental dynamics becomes necessary \citep{zeraati2025optimal}.
Translated to perception, the richness of an agent's model of environmental
dynamics should be legible in its switching statistics -- a prediction that
can be tested across species.

\citet{whyte2026minimal} classify value-based accounts of this kind among ``related
approaches based upon reinforcement learning'', which may, in principle, be
formally equivalent to active inference. We do not disagree that equivalences
can be constructed within a given task. The more substantive question,
however, is whether epistemic value and perceptual value lead to different
predictions about which agents, in which environments, switch in which ways;
here we suspect that the two framings will come apart, most visibly across
species. The foraging perspective also offers a novel angle for active
inference models themselves, suggesting how they might approach phenomena such
as perceptual switching -- and the balance between exploration and
exploitation that underlies it -- more precisely.

\section*{Concluding remarks}

Minimal theories earn their keep by being tractable, and \citet{whyte2026minimal} have
built one that deserves to be taken seriously. Our suggestion is that the way
to make such a theory richer, while keeping it minimal, is to let ecological
and evolutionary incentives carry some of the explanatory load that is
currently borne by hand-specified model structure. Future minimal frameworks
for higher cognitive functions can leverage these incentives
to become richer yet remain simple. A theory that
explains not only how a perceptual switch is computed, but why switching
exists at all and why its tempo differs across the animal kingdom, would be a
substantial addition to the minimal theory proposed by \citet{whyte2026minimal}.

\printbibliography

\end{document}